\documentclass[]{aa}  

\usepackage{graphicx}
\usepackage{txfonts}
\usepackage{subcaption}         
\usepackage{lscape}             
\usepackage{placeins}           
\usepackage{orcidlink}  
\usepackage[normalem]{ulem}
\usepackage{float}
\usepackage{stfloats}
\begin{document} 

\title{Morphological classification of eclipsing binaries from the GAIA survey using a computer vision method}

\author{\v{S}. Parimucha  \inst{1}\thanks{Corresponding author: \email{stefan.parimucha@upjs.sk}}\orcidlink{0000-0002-1516-1216}
        \and M. Gabdeev   \inst{1}\orcidlink{0000-0002-7084-5637}
        \and M. Va\v{n}ko \inst{2}\orcidlink{0000-0002-2798-6944}
        \and Y. Markus    \inst{1}\orcidlink{0009-0006-1652-8581}
        \and O. Vozyakova \inst{1}\orcidlink{0000-0001-7177-0609} 
}
\institute{Institute of Physics, Faculty of Science, University of Pavol Jozef \v{S}af\'arik, Park Angelinum 9, 040~01, Ko\v{s}ice, Slovakia\\       
     \and Astronomical Institute of the Slovak Academy of Sciences, Tatransk\'a Lomnica, SK-059~60 Vysok\'e Tatry, Slovakia\\ 
     }
     
\date{Received ; accepted}

\abstract{The Gaia DR3 catalogue contains over 2.1 million eclipsing binary candidates, representing an unprecedented dataset for statistical studies of binary stellar populations. Morphological classification of these systems into physically meaningful categories is a prerequisite for systematic light-curve modelling and parameter determination.}
{We present a hierarchical computer-vision pipeline for the morphological classification of Gaia DR3 eclipsing binaries into detached (EA/EB-type) and overcontact (EW-type) systems, followed by the identification of starspot signatures in both morphological classes.}
{We fine-tuned a pre-trained ResNet-18 convolutional neural network on synthetic light curves generated with the ELISa code. A multi-channel image representation encodes the phase-folded light curve, its polar transformation, and the flux gradient into a 3-channel, 128×128-pixel image. A tailored augmentation scheme, including realistic noise injection, bad-point simulation, phase shifts, and bimodal subsampling, calibrated to the Gaia cadence distribution, bridges the gap between the synthetic and real domains. A second model uses wavelet decomposition and adaptive flux-stretching channels to detect starspot modulations in already classified light curves. 
}
{The binary classifier \texttt{model\_binary} achieves 95.6\% accuracy on the synthetic test set. Applied to the full Gaia DR3 EB catalogue, it classifies 874,909 systems (40.1\%) as EW-type and 1,309,390 systems (59.9\%) as EA/EB-type. 
Cross-validation against catalogues of known EW and EA/EB-type binaries supports the consistency of this approach. The spot classifier \texttt{model\_spot} achieves 97.4\% accuracy for EW-type and 84.5\% for EA/EB-type systems on the synthetic test set. The resulting period distributions recover known statistical properties of both morphological classes,  which confirms the consistency of our classification model.}{}


\maketitle

\section{Introduction}
Eclipsing binary stars (EBs) play a vital role in advancing our understanding of the universe. These gravitationally bound systems exhibit periodic brightness variations as one component passes in front of the other, producing light curves that encode direct geometric and physical information \citep{kallrath01, 10.1088/978-0-7503-1287-5}. When combined with radial velocity data, EBs enable model-independent measurements of stellar masses and radii, often with precision better than a few per cent \citep{Pribulla2000}, providing key constraints on stellar evolution models. They also probe stellar activity, tidal interactions, and mass-transfer processes. In particular, overcontact systems, in which both components fill and share a common Roche lobe, represent an advanced stage of binary evolution and are linked to stellar mergers and blue straggler formation \citep{2001icbs.book.....H}. Despite their importance, selection biases and the photometric precision of ground-based surveys have long limited the number of well-characterised EBs \citep{2015ASPC..496..164S, 2017yCat.5152....0S, 2021ApJS..254...10L}. 

The ESA Gaia mission, launched in 2013, transformed stellar and Galactic astrophysics through high-precision astrometry, photometry, and spectroscopy for more than one billion stars \citep{2016A&A...595A...1G}. Through continuous all-sky scanning, Gaia delivers multi-epoch observations in the broad $G$ band, integrated blue ($BP$) and red ($RP$) photometry, and radial velocities for bright sources. The combination of astrometric precision and long temporal baseline enables not only detailed mapping of the structure and kinematics of the Milky Way, but also systematic characterisation of stellar variability on an unprecedented scale.

Gaia Data Release 3 (DR3) provided a catalogue of over 2.1 million EB candidates, greatly expanding the known population of these systems \citep{2023A&A...674A...1G, 2023A&A...674A..16M}. However, the dataset's scale makes traditional light-curve modelling approaches, such as PHOEBE \citep{Prsa2005} or ELISa \citep{2021A&A...652A.156C}, impractical for large surveys, as they require prior knowledge of the system morphology and suitable initial parameter estimates. 
Visual inspection or simple geometric fitting alone \citep{2023A&A...674A..16M} is insufficient to capture the physical nature of EBs. Automated, physically motivated morphological classification is therefore an essential first step toward systematic parameter determination.

Historically, EBs have been classified into three phenomenological groups: Algol (EA), $\beta$ Lyrae (EB), and W Ursae Majoris (EW), based on the shape of their light curves. These classes broadly reflect the systems' Roche-lobe geometry, commonly described as detached, semi-detached, and overcontact configurations \citep{1959cbs..book.....K}.  However, the boundaries between the classes are often ambiguous and depend on light-curve quality, phase coverage, and additional effects such as stellar spots or ellipsoidal variability. Moreover, the classical scheme does not cleanly map onto the physical parameters required by modern light-curve modelling codes, motivating a transition toward physically based classification schemes.

Several studies have applied machine-learning methods to classify eclipsing binaries. \citet{2006A&A...446..395S} used Bayesian neural networks trained on Hipparcos data to classify EBs into seven phenomenological groups. \citet{2021A&C....3600488C} combined bidirectional Long Short-Term Memory (LSTM) and a one-dimensional convolutional network (CNN) model trained on synthetic light curves to distinguish detached and contact systems with 98\% accuracy, later extended by \citet{2024CoSka..54b.167P} to include spotted systems. \citet{2025CoSka..55c.357K} applied a pre-trained VGG-19 computer vision model to classify four EB types, achieving 91\% accuracy on Kepler and TESS data, but only 64\% on Gaia DR3 data. More recently, \citet{2025A&C....5300998P} used ResNet-50 and ViT computer vision models to classify detached and overcontact systems, including spot-related subclasses. This physically motivated scheme forms the basis of the present work.

A major limitation of previous studies is the domain gap between synthetic and real photometric data. Although models perform well on synthetic datasets, their accuracy decreases for real Gaia DR3 observations, as shown by \citet{2025CoSka..55c.357K} and by the overcontact misclassification and unreliable spot detection reported by \citet{2025A&C....5300998P}. Reducing this gap is therefore a major challenge for machine-learning classification in large photometric surveys such as Gaia.

In this paper, we present an improved hierarchical classification pipeline addressing this challenge, using two fine-tuned ResNet-18 models for detached/overcontact classification and subsequent spot detection. The structure is as follows: Section 2 describes the datasets, Section 3 describes the data representation and models, Section 4 describes the performance and validation, Section 5 describes the statistical results for the Gaia EB sample, and Section 6  summarises our conclusions.

\section{Datasets}
\subsection{Gaia light curves of EBs}


For our classification task, we used only Gaia DR3 $G$ band photometry. We chose this because of observational and methodological considerations. The Gaia $G$ band provides the highest photometric precision among the three Gaia passbands ($G$, $BP$, $RP$), owing to its broad wavelength coverage and optimised design for astrometric and photometric measurements \citep{2021A&A...649A...3R}. In comparison, $BP$ and $RP$ fluxes are derived from low-resolution spectrophotometry and typically exhibit higher scatter and lower signal-to-noise ratios, especially for faint sources \citep{2023A&A...674A...2D}. Because the classification task addressed in this paper is morphology-driven, stable flux measurements matter more than colour information. 

Furthermore, the number of $G$ band measurements per source is systematically larger than in $BP$ and $RP$, thereby directly improving phase coverage and reducing ambiguity in the phase-folded light curves.

\begin{figure}[t]
    \centering
    \includegraphics[width=1.\linewidth]{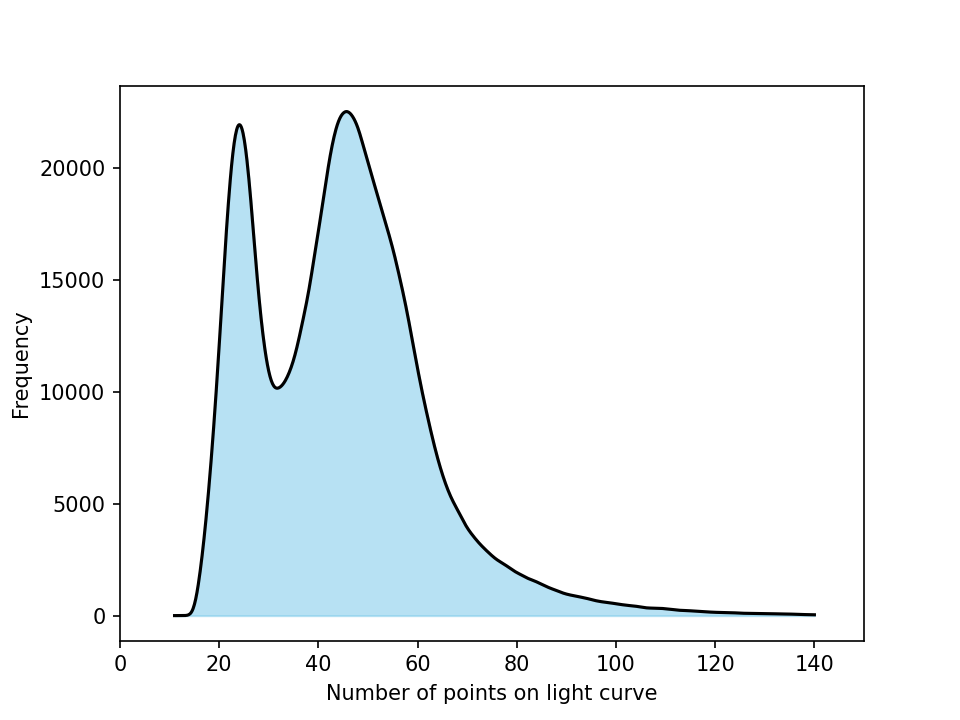}
    \caption{Distribution of data-point frequencies in Gaia EB light curves. }
    \label{fig:points_dist}
\end{figure}

We used all sources in the Gaia DR3 EB catalogue with valid G-band phase-folded light curves. The minimum number of valid $G$-band observations across all catalogue entries is 16. The histogram of the number of data points across all Gaia EB light curves (Figure~\ref{fig:points_dist}) spans approximately 16 to 140 points, with a bimodal structure peaking at approximately 22 and 48 points, which directly motivated our subsampling augmentation strategy (Section ~\ref{sec:augmentation}).


We adopted the orbital period and reference epoch from the Gaia DR3 EB catalogue \citet{2023A&A...674A..16M}. We normalised the light curves to the maximum flux, preserving the different depths of the minima, which is crucial for morphological classification. In total, we analysed 2,184,299 light curves.

\subsection{Training dataset}

A key challenge in training computer vision models is obtaining a large, balanced, and accurately labelled dataset. For EBs classification, this requires sufficient light curves across all classes. Published EB catalogues are limited by small sample sizes, inconsistent or uncertain classifications, heterogeneous photometric quality, and strong class imbalance. We therefore adopt a synthetic data approach, since EB morphology and light-curve shape are fully determined by physical parameters and orbital geometry, thereby enabling the generation of arbitrarily large, perfectly labelled, and balanced datasets spanning both detached and overcontact configurations, including systems with stellar spots. 

We generated synthetic light curves with the ELISa code \citep{2021A&A...652A.156C}, which provides binary modelling, morphological classification, and rapid light curve synthesis with internal consistency checks. For each combination of input parameters, ELISa verifies that the resulting physical quantities — including surface potentials, limb-darkening coefficients, and Roche-lobe geometry — are self-consistent and physically valid before computing the light curve. We reject and resample parameter combinations that fail these checks, ensuring the training set contains only physically realisable configurations. 
%

We divide our training set into two morphological configurations: EA/EB-type and EW-type. This division follows the two model families used in light-curve synthesis and analysis, which differ in how they parametrise the Roche geometry. In the first family, two independent surface potentials, $\Omega_1$ and $\Omega_2$, describe the components, and neither component overflows its Roche lobe. This family comprises well-detached systems (detached configurations, Algol-type, EA) and systems in which one component fills or nearly fills its Roche lobe (semi-detached configurations, classically associated with the $\beta$~Lyr-type, EB). In the second family, both components share a common envelope described by a single potential $\Omega = \Omega_1 = \Omega_2$, which produces continuously varying light curves, usually with similar minima (overcontact configurations, W~UMa-type, EW). Because the two families require different parametrisations in light-curve modelling codes, a first morphological decision between them is a prerequisite for any subsequent light-curve solution.


Physical parameters for both configurations were sampled from uniform distributions within the ranges in Table \ref{tab:parameters}. These ranges, especially for EA/EB-type systems, reflect typical observed configurations rather than the full theoretical parameter space \citep{2015ASPC..496..164S, 2021ApJS..254...10L}. The mass ratio is defined as $q = M_2/M_1$, where component 1 (primary) is the hotter one ($T_1 > T_2$) following ELISa's internal convention. Mass ratios q > 1 correspond to systems in which the hotter component is less massive than its companion, which is physically valid in evolved or post-mass-transfer systems. For EW-type systems, the range is restricted to q = 0.07–1.0, consistent with the observed W UMa population. We accepted parameter combinations only if ELISa's internal morphological classifier confirmed the intended configuration. For EA/EB-type systems, acceptance required both components to lie strictly within their Roche lobes: $\Omega_1>\Omega_{L1}(q)$  and $\Omega_2>\Omega_{L1}(1/q)$, where $\Omega_{L1}(q)$ is the potential at the inner Lagrangian point computed for the given $q$. For EW-type systems, acceptance required the shared potential to satisfy 
$\Omega_{L2}(q) < \Omega_1 = \Omega_2 < \Omega_{L1}(q)$, ensuring the system lies between the inner and outer critical surfaces. Parameter combinations failing these criteria were rejected and resampled. The overall rejection rates are relatively large, about 96\% and 91\% for EA/EB-type systems and EW-type systems, respectively. We sampled inclinations uniformly to ensure adequate morphological coverage across all inclination regimes, not to replicate the observational selection function of the Gaia EB catalogue. We excluded systems with no detectable eclipse; we accepted a light curve only if the primary eclipse depth exceeded 0.01 in normalised flux. 

Each light curve was computed at 100 uniformly spaced orbital phases in the interval [0,1] and normalised to unit maximum flux. For spotted systems, we randomly assigned spots to one or both components, with parameters drawn from Table \ref{tab:parameters}. We considered only cool spots, with a fixed temperature factor k = 0.8. Spot sizes were chosen to ensure detectability in the light curves, corresponding to angular radii above $\approx$ 5$^\circ$. Spot colatitudes are measured from the stellar north pole. We restricted spot longitudes to avoid the substellar region because spots there are either fully or partially occulted during eclipse, or produce flux variations that are morphologically degenerate with the eclipse signal itself.

Four base datasets were generated in the Gaia $G$ band: EA/EB-type without spots, EA/EB-type with spots, EW-type without spots, and EW-type with spots, each containing 500,000 LCs. From these, we constructed three training datasets. The first is a balanced binary dataset with 50,000 randomly selected LCs from each base set (200,000 total). The second contains 50,000 EA/EB-type LCs without spots and 50,000 with spots (100,000 total), and the third contains the equivalent EW-type subsets.

\begin{table}[t]
    \centering
    \caption{Intervals of physical parameters used to generate synthetic light curves for EA/EB-type and EW-type binaries with ELISa. }
    \vspace{0.3cm}
    \begin{tabular}{r|c c}
    \hline
         & EA/EB-type & EW-type \\
         \hline
     orbital inclination $i$         & 30-90$^\circ$ & 30-90$^\circ$ \\
     mass ratio $q=M_2/M_1$         & 0.01-2.0 & 0.07-1.0\\
     potential of primary $\Omega_1$  & 2-6 & 1.8-4.0\\
     potential of secondary $\Omega_2$  & 2-6 & $\Omega_2$ = $\Omega_1$\\
    temperature ratio $T_1/T_2$  & 0.7-2 & 0.8-1.4\\
     \hline
     \multicolumn{3}{l}{parameters of the spot}\\
     \hline
     longitude $lon$  & \multicolumn{2}{c}{30.0-330$^\circ$}\\
     colatitude $lat$  & \multicolumn{2}{c}{0-180$^\circ$}\\
     angular radius $r$    & \multicolumn{2}{c}{5.0-30$^\circ$}\\
     temperature factor $k$    & \multicolumn{2}{c}{0.8} \\
     \hline
    \end{tabular}\\
    \label{tab:parameters}
\end{table}

\begin{figure*}
    \centering  
    
    \includegraphics[width=1.0\linewidth]{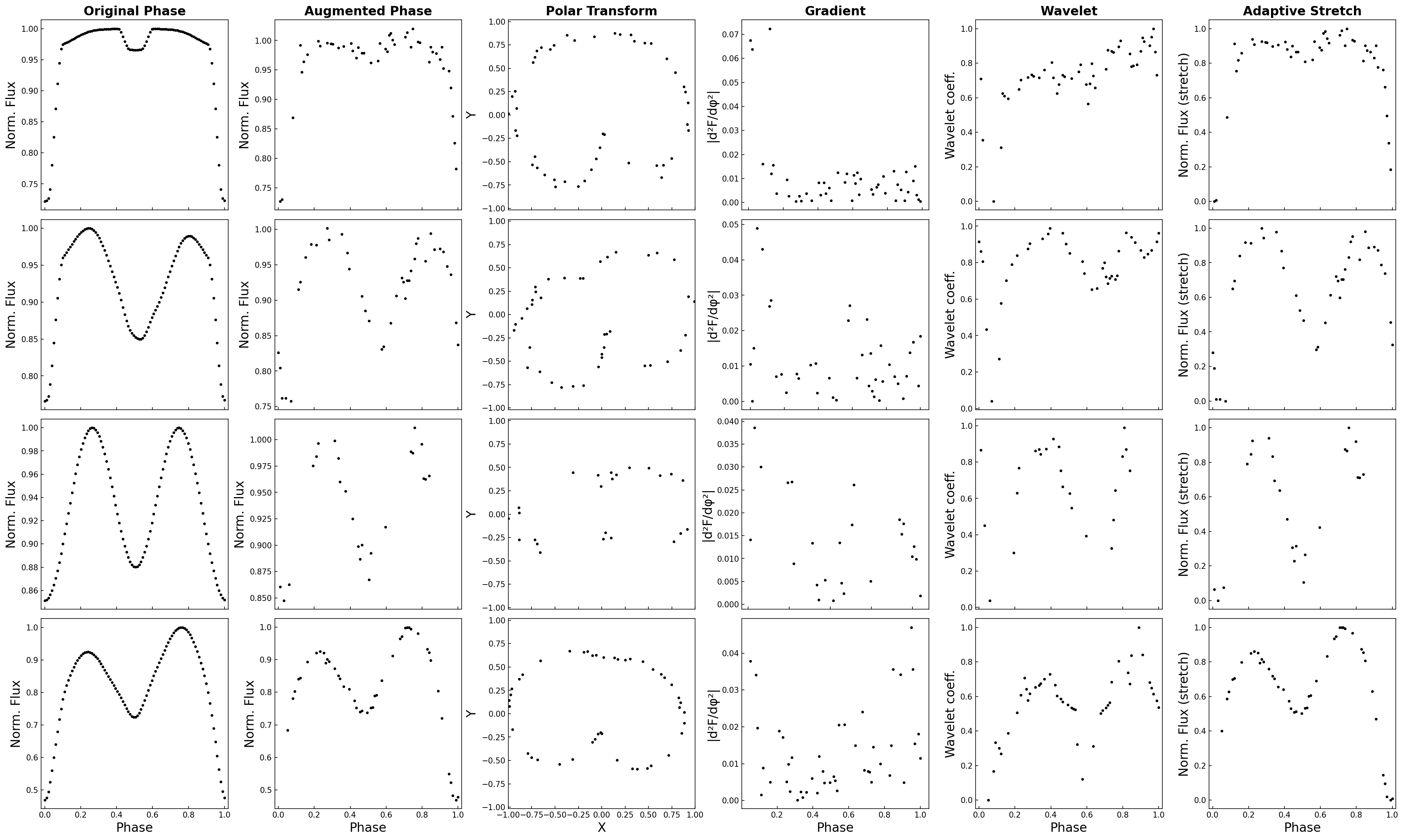}
    \caption {Examples of synthetic (left) and augmented LCs in different channels (phase folded, polar transformation, gradient, wavelet and adaptive stretch) used in \texttt{model$\_$binary} and \texttt{model$\_$spot} for EA/EB-type (the first two lines) and EW-type (last two lines) systems.}
    \label{fig:examples}
\end{figure*}

\section{Data representation and models}
\subsection{Motivation and baseline}
Our starting point is the model presented in \cite{2025A&C....5300998P}, which represents EB light curves using a polar coordinate transformation and a hexagonal binning (hexbin) of the phase-folded data points, encoding point density as pixel intensity. When applied to the full set of Gaia DR3 EB light curves, this model performs noticeably worse than its synthetic-data benchmarks suggest. Misclassification rates increase substantially for LCs with fewer data points, and spot detection is unreliable. We attribute this performance degradation to two related causes: the hexbin representation smooths out the sparse, irregular structure of real Gaia LCs, effectively making synthetic and real data look more different from each other than they actually are, and the original augmentation strategy was not specifically calibrated to the Gaia cadence distribution, leaving the model poorly prepared for the degree of sparseness found in real observations. The models introduced in this paper directly address both of these limitations.


\subsection{Augmentation strategy}
\label{sec:augmentation}

We first describe the augmentation pipeline, which bridges the gap between synthetic training data and real Gaia observations. We apply four augmentation steps sequentially to each synthetic light curve during training.
\begin{enumerate}
    \item {\bf Noise injection:} Gaussian noise with a standard deviation sampled uniformly in the range 0.005–0.02 is added to the flux values. This range was chosen to match the photometric noise level of Gaia $G$ band light curves \citep{2021A&A...649A...3R} and to make the model robust to variations in signal-to-noise ratio (SNR) across the catalogue.
    \item{\bf Outliers injection:} A small number of artificial outlier points are inserted to simulate sensor artefacts such as cosmic ray strikes and data processing failures. This discourages the model from over-relying on individual data points and encourages it to focus on the global shape of the light curve.
    \item{\bf Phase shift:} The light curves are shifted by a random phase offset drawn uniformly in the range of $\pm 0.05$. This simulates imprecision in the orbital period and reference epoch inherited from the Gaia DR3 EB catalogue, ensuring the model can recognise the morphological class regardless of the horizontal positions of light-curve features in the image.
    \item{\bf Subsampling:} This is probably the most consequential augmentation step. Real Gaia light curves are sparsely and irregularly sampled, in contrast to the dense, uniformly spaced synthetic light curves generated. To quantify the sampling distribution, we constructed a histogram of the number of data points across all Gaia EB light curves (Figure~\ref{fig:points_dist}). This distribution is clearly bimodal, with modes at approximately 22 and 48 points. During training, we randomly subsample each synthetic light curve to a number of points drawn from one of these two modes. This prevents the model from relying on the dense, continuous appearance of synthetic curves and forces it to learn morphological features that remain recognisable even when a large fraction of the points are missing.
\end{enumerate}

We note that this augmentation scheme is a simplification of the true Gaia observational model. The bimodal subsampling reproduces the distribution of the number of observations,  but not the full structure of Gaia's irregular cadence or clustered sampling patterns. The phase shift simulates an uncertain reference epoch but not cumulative phase drift caused by period errors, which would require re-folding with a perturbed period. For the short-period systems that dominate the sample ($P < 1$ day for EW-type, most EA/Eb-type at $P < 10$ days), Gaia DR3 period uncertainties are sufficiently small that phase drift over the 34-month observing baseline remains well below one cycle. 


\subsection{Binary morphology classifier \texttt{model$\_$binary}}

To classify between EW-type and EA/Eb-type systems, we fine-tuned a pre-trained ResNet-18 convolutional neural network (CNN) \citep{7780459}. We chose ResNet-18 because it is computationally efficient, fast to train, and well-suited to binary classification tasks, while still offering sufficient representational capacity for the complexity of LC morphology.

Because ResNet-18 expects a three-channel (RGB) image as input, we represent each one-dimensional light curve as three distinct 128 × 128 pixel images, one per channel. Rather than encoding the same information three times, each channel encodes a physically distinct view of the same light curve. This multi-channel representation serves two purposes: it enables transfer learning from pre-trained convolutional filters trained on natural RGB images, and it gives the network complementary information that no single representation can capture.
The three channels are constructed as follows:
\begin{itemize}
    \item {\bf Channel 1 — Phase diagram:} The standard phase-folded light curve is rendered as a scatter plot, with orbital phase on the horizontal axis and normalised flux on the vertical axis. This is the most direct and intuitive representation of EB data and provides the network with the classic morphological information that distinguishes, for example, the flat-bottomed minima of EA/EB-type systems from the continuously varying flux of EW-type systems.
    \item{\bf Channel 2 — Polar transformation:} The phase-folded light curve is mapped into polar coordinates, with orbital phase mapped to the angular coordinate and normalised flux to the radial coordinate. Unlike the hexbin polar representation of \citet{2025A&C....5300998P}, we render individual data points without binning, preserving the sparse, irregular structure of real Gaia light curves. This representation has two advantages: it makes the light curve symmetry between the two eclipses geometrically explicit, and it eliminates the edge discontinuity in the standard phase diagram, where phase 0 and phase 1 are the same point but appear at opposite ends of the image.
    \item{\bf Channel 3 — Flux gradient:} The numerical derivative of the flux with respect to phase is rendered as a scatter plot. This channel acts as a feature-engineering layer that emphasises rapid transitions in the light curve — specifically the ingress and egress phases of the eclipses. In EA/EB-type systems, these transitions are sharp and localised, whereas in EW-type systems they are gradual and spread over a wide phase range. The gradient channel, therefore, encodes information that is complementary and more discriminating than the flux itself.
\end{itemize}

\subsection{Spot classifier: \texttt{model\_spot}}
\label{sec:spotmodel}
Once \ texttt {model\_binary} classifies a light curve as EA/EB-type or EW-type, it passes it to \texttt{model\_spot}, which determines whether the light curve shows evidence of a spot on one of the components. Spot detection is substantially harder than binary morphology classification: spot-induced flux modulations are typically small in amplitude, partially overlap with the morphological features used by \texttt{model$\_$binary}, and can easily be mistaken for photometric noise. A different channel combination is therefore needed — one that suppresses the dominant geometric signal of the eclipses and amplifies the residual asymmetries introduced by spots. We train two separate instances of \texttt{model\_spot}, one for EA/EB-type systems and one for EW-type systems, because the typical amplitude and morphological context of spot modulations differ between the two classes. Both instances share the same three-channel architecture and ResNet-18 backbone, but are trained on their respective datasets.

The three channels of \texttt{model\_spot} are:
\begin{itemize}
    \item {\bf Channel 1 — Flux gradient:} The same gradient channel used in \texttt{model$\_$binary}. Spots cause localised slope changes outside the eclipse regions, which appear as anomalous features in the gradient image that would be absent in an unspotted light curve.
    \item {\bf Channel 2 — Wavelet detail coefficients:} A Discrete Wavelet Transform (DWT) using the Daubechies-1 (Haar) wavelet is applied to the flux. The Haar wavelet is particularly sensitive to abrupt, localised changes in a signal, making it well-suited to detecting the onset of spot modulations. The transform decomposes the light curve into smooth (approximation) and fine-scale (detail) components; this channel retains only the detail coefficients, which represent high-frequency residuals after subtracting the low-frequency trend (smooth light curve baseline). Spot-induced variations that are invisible in the standard flux representation can become prominent in this channel.
    \item {\bf Channel 3 — Adaptively stretched flux:} The flux is rescaled using percentile-based clipping, retaining values between the 1st and 99th percentiles. This local normalisation removes the influence of the absolute eclipse depth and emphasises the morphology of the minima and out-of-eclipse variations. Because all synthetic training light curves are normalised to a maximum flux of unity, this adaptive stretching ensures that shallow spot modulations are represented at consistent contrast regardless of the primary eclipse depth.
\end{itemize}

The ResNet-18 backbone of \texttt{model\_spot} is extended with a custom classification head: a fully connected layer with 256 nodes and ReLU activation, followed by a dropout layer with a 10\% dropout rate to reduce overfitting, and a final two-node softmax output layer that produces a probability distribution over the classes "spot" and "no spot."
To further stabilise predictions, we apply Test-Time Augmentation (TTA). Rather than classifying each LC from a single forward pass, the model performs five independent evaluations, each with a different random noise and subsampling realisation drawn from the same distributions used during training. The model averages the five output probability distributions to produce the final classification. This reduces the prediction's sensitivity to the specific noise realisation of any individual observation.

Figure~\ref{fig:examples} shows examples of synthetic light curves of both types, along with the corresponding augmented channels.


\section{Model performance}
\subsection{Performance on synthetic test data}
\label{sec:performance}

Our classification pipeline is hierarchical. First, \texttt{model\_binary} distinguishes between EA/EB-type and EW-type systems. Then, we apply \texttt{model\_spot} separately to each class to identify spotted systems. We evaluated performance on synthetic validation data not used during training. \texttt{model\_binary} was trained using 200,000 synthetic light curves (80\% for training and 20\% for validation). Two instances of \texttt{model\_spot} were each trained on 100,000 light curves (50,000 spotted and non-spotted systems combined per class), using the same 80/20 split. All models were trained on a local workstation with an AMD Ryzen 9 9950X CPU, 128 GB of RAM and an NVIDIA GeForce RTX 5070 Ti with 16 GB of VRAM. PyTorch\footnote{https://pytorch.org} was used with CUDA acceleration, and early stopping was employed to prevent overfitting. For \texttt{model\_binary}, a pre-trained ResNet-18 backbone was adapted by replacing the final fully connected layer with a two-neuron output. For \texttt{model\_spot}, the custom classification head described in Section~\ref{sec:spotmodel} was added. 

Table~\ref{tab:model_accuracy} summarises the results. The confusion matrices and training and validation performances are shown in Appendix Figures \ref{fig:confusion} and \ref{fig:curves}. \texttt{model\_binary} achieves 95.6\% accuracy, 95.4\% recall and 95.7\% F1 score, indicating balanced performance without class bias. This is crucial for reliable morphological fractions in the Gaia catalogue. To test the robustness of \texttt{model\_binary} against sparse sampling, we evaluated it on the validation set (40,000 synthetic light curves) subsampled to a fixed number of points $N_\mathrm{obs}$ (Figure~\ref{fig:performance}). Accuracy decreases gradually with decreasing $N_\mathrm{obs}$, from 97.3\% at 100 points to 89.3\% at the Gaia minimum of 16 points. The recall of the two classes differs by less than about 1\% point over the Gaia range, so the classifier is not biased toward either class at low $N_\mathrm{obs}$. The overall accuracy of 95.6\% in Table~\ref{tab:model_accuracy} is the average over the Gaia-like distribution of $N_{obs}$.

The EW-type spot classifier \texttt{model\_spot-over} achieves 97.4\% accuracy, 95.4\% recall and 97.3\% F1 score, reflecting its robust performance. This is expected physically, as EW-type systems produce smooth, tidally dominated light curves in which spot-induced asymmetries are easier to detect. The EA/EB-type spot classifier \texttt{model\_spot-det} performs less well, achieving 84.5\% accuracy, 70.1\% recall and 81.9\% F1-score. The low recall indicates that about 30\% of spotted EA/EB-type systems are missed; mainly strong spot signals are captured, while subtle variability is lost due to sparse Gaia sampling and photometric noise. Therefore, the recall of 70.1\% represents an upper bound on the true spot fraction in EA/EB-type systems, suggesting that the catalogue of spotted EBs is incomplete with a non-negligible fraction of genuinely spotted systems classified as unspotted.

\begin{table}[t]
\centering
\caption{Classification performance for \texttt{model\_binary} and \texttt{model\_spot} applied to EA/EB-type and EW-type EBs.}
\label{tab:model_accuracy}
\begin{tabular}{lccc}
\hline
Model & Accuracy & Recall & F1-Score \\
\hline
\texttt{model\_binary}            & 95.6\%       & 95.4\%      & 95.7\%    \\
\texttt{model\_spot - det}        & 84.5\%       & 70.1\%      & 81.9\%    \\
\texttt{model\_spot - over}       & 97.4\%       & 95.4\%      & 97.3\%   \\
\hline
\end{tabular}
\end{table}

\subsection{Validation against external catalogues} 
\label{sec:validation}

Performance on synthetic data does not guarantee generalisation to real observations. We therefore validated our model's performance using four external catalogues with independent morphological classifications: WUMaCat of individually studied W~UMa-type systems, \citep{2021ApJS..254...10L}, DEBCat catalogue of detached binaries \citep{2015ASPC..496..164S}, the ASAS-SN detached EB catalogue \citep{2022MNRAS.517.2190R}, and the OGLE catalogue of EBs in Galactic Bulge \citep{2016AcA....66..405S}. 

Results are summarised in Table~\ref{tab:model_catalogs_cross}. Of 688 WUMaCat systems, 505 were found in the Gaia DR3 EB catalogue; 485 (96.0\%) were correctly classified as EW-type by \texttt{model\_binary}, consistent with the synthetic performance (95.6\%). Misclassifications likely arise from edge cases, poor Gaia sampling, low inclination, or weak eclipse signatures. All 92 DEBCat systems present in the Gaia EB catalogue were correctly classified as EA/EB-type, as expected for well-separated binaries with clear eclipse morphology. The ASAS-SN sample provides a larger test: 27,782 of 35,576 systems (78.1\%) were cross-matched to Gaia, and 26,886 (96.8\%) were correctly classified as EA/EB-type, confirming robust performance across a heterogeneous dataset. 

The OGLE Galactic Bulge catalogue \citep{2016AcA....66..405S} divides EBs into contact (C) and non-contact (NC) systems, a division that closely corresponds to our EW-type and EA/EB-type classes, respectively. The OGLE classification scheme is based on template fitting and visual inspection of light curves \citep{2016AcA....66..405S}. Cross-matching with the Gaia DR3 EB catalogue yielded 85,471 common sources ($\sim$19\% of the 450,598 OGLE systems). The classification agreement was 64.8\% for contact and 68.5\% for non-contact systems. Three main factors explain the disagreement. First, the OGLE classification scheme, which does not fully reflect physically based Roche-lobe classification. This can make morphological discrimination, mainly near the contact/non-contact boundary, less reliable. The second contribution concerns data quality, specifically sparse sampling of Gaia data. A detailed analysis of this problem requires a multicolour classification scheme, which is beyond the scope of this paper. Representative examples of discrepant light curves are shown in Appendix Figure~\ref{fig:missclas}. Finally, a fraction of OGLE periods in the dense Galactic Bulge field may be affected by blending or period aliases, which would alter the folded light-curve morphology seen by our classifier. We note that the 66.7\% agreement reflects differences between the two classification schemes rather than an error rate in either. 

\subsection{Spot detection validation against WUMaCat}

WUMaCat includes literature-based notes on spotted systems, allowing validation of \texttt{model\_spot} on real data. Of the 505 WUMaCat systems in the Gaia DR3 EB catalogue, our model correctly identified 271 (55.9\%) as spotted. A further 124 (26.6\%) were flagged as spotted by the model but have no spot annotation in WUMaCat, while 85 (17.5\%) are listed as spotted in WUMaCat but were not detected. These discrepancies reflect the heterogeneous nature of WUMaCat annotations, which combine results from multiple independent studies with different photometric passbands, data quality, time coverage, modelling codes, and assumptions (e.g., fixed vs free spot latitude, limb-darkening treatment, and detection thresholds). In addition, stellar spots are intrinsically variable and may evolve or disappear between earlier ground-based observations and the Gaia epoch. Given this heterogeneity, the 55.9\% agreement on true positives represents a solid result. 26.6\% of newly flagged systems likely correspond to Gaia-epoch spot activity not captured in older literature or to insufficiently observed systems, while the 17.5\% missed cases are likely real but below our model's detection sensitivity. Since the model is sensitive mainly to spots with diameters above $\approx 5^\circ$, smaller or low-contrast spots are often undetectable in Gaia’s sparsely sampled $G$ band light curves.

\begin{table}[t]
\centering
\caption{Actual number (N) of eclipsing binary systems in different catalogues, number of cross-identifications (CI) with Gaia catalogue and number (PI) and fraction of positive classifications.}
\label{tab:model_catalogs_cross}
\begin{tabular}{lcccc}
\hline
Catalogue & N & CI & PI & Fraction \\
\hline
WUMaCat   & 688       & 505      & 485     &   96.0\%\\
DEBCat    & 195       & 92       & 92     &   100.0\% \\
ASAS-SN   & 35,576    & 27,782   & 26,886  &   96.8\% \\ 
OGLE4     & 450,598    & 85,471  & 57,005  &  66.7\% \\
\hline
\end{tabular}
\end{table}

\section{Classification of Gaia EBs and their statistics}

\subsection{Overview of classified sample}

First, we applied \texttt{model\_binary} to all 2,184,299 preprocessed (phase-folded and normalised) Gaia $G$-band light curves from the Gaia DR3 EB catalogue. The model classified 874,909 systems (40.1\%) as EW-type and 1,309,390 systems (59.9\%) as EA/EB-type. In the second step, we applied \texttt{model\_spot} independently to both groups to identify systems with spots. Among EA/EB-type EBs, 73.4\% (965,547) were classified as having no spot and 26.6\% (343,843) as spotted. Among EW-type EBs, the spotted fraction is substantially higher: 54.8\% (479,433) were classified as spotted and 45.2\% (395,476) as with no spot. The results are summarised in Table~\ref{tab:numbers}.

The higher spotted fraction in EW-type systems is expected on physical grounds. EW-type binaries are tidally locked, rapidly rotating, and magnetically active, all of which promote the formation of large cool starspots. The lower spotted fraction among EA/EB-type systems is consistent with the lower average activity level of this more heterogeneous population, and with the reduced sensitivity of \texttt{model\_spot-det} noted in Section \ref{sec:performance}, the true spotted fraction in EA/EB-type systems is likely higher than the 26.6\% recovered here.

The statistical properties of the classified sample provide an important consistency check on the classification results. Since we do not have model-independent physical parameters such as masses, radii, or luminosities for the vast majority of these systems,  determining these requires full light curve solutions that are impractical at this scale; we restrict our statistical analysis to the two quantities available directly from the Gaia DR3 catalogue: the orbital period and the effective temperature from the GSP-Phot pipeline.

\begin{table}[t]
\centering
\caption{Numbers of EA/EB-type and EW-type EBs classified by \texttt{model\_binary} and counts of spotted and non-spotted systems in both groups classified by \texttt{model\_spot}.}
\label{tab:numbers}
\begin{tabular}{cc|cc}
\cline{1-4}
  \multicolumn{2}{c|}{EA/EB-type}   & \multicolumn{2}{c}{EW-type} \\
  \multicolumn{2}{c|}{1,309,390}  & \multicolumn{2}{c}{874,909} \\
  \cline{1-4}
  spot & no spot & spot & no spot \\
  343,843 & 965,547 & 479,433 & 395,476 \\
  \cline{1-4}
\end{tabular}
\end{table}

\subsection{Period distributions}

\begin{figure}[t]
    \centering
   \includegraphics[width=1\linewidth]{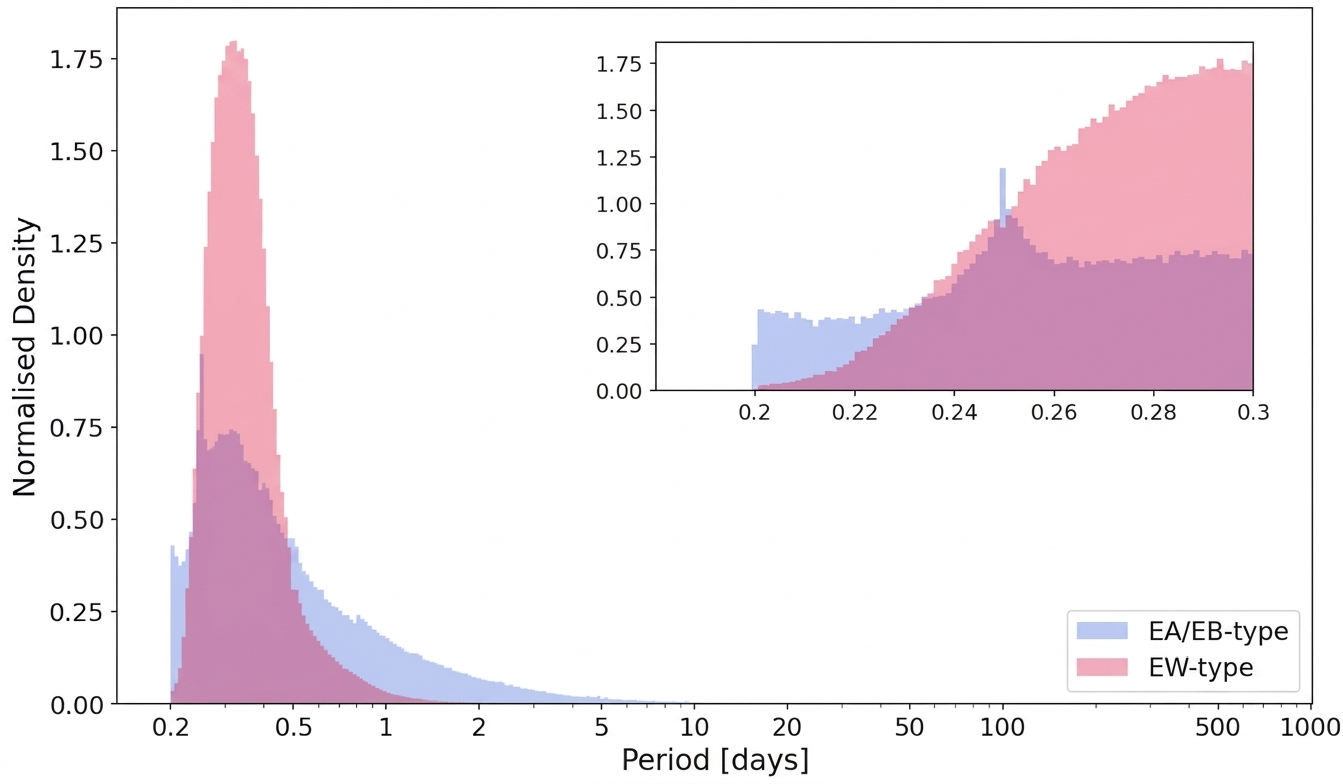}
    \caption{Period distribution (on a logarithmic scale) of normalised density for EA/EB-type and EW-type Gaia EBs and a detailed view of the short-period range $<0.3$ days.}
    \label{fig:period_distribution_density}
\end{figure}

The period distributions of normalised density for EA/EB-type and EW-type EBs (Figure~\ref{fig:period_distribution_density}) as well as frequency counts for both groups (Figure~\ref{fig:period_distribution}) show distinct, physically consistent morphologies, providing an internal consistency check of \texttt{model\_binary}. EA/EB-type systems span a wide range up to $\sim$1000 days, with a broad maximum at 0.4–0.6 days, while EW-type systems are confined almost entirely to P $<$ 1 day, peaking at 0.3–0.4 days. These features agree with large surveys such as ASAS  \citep{2006MNRAS.368.1319R, 2007MNRAS.382..393R, 2022MNRAS.517.2190R}, OGLE \citep{2013AcA....63..115P, 2016AcA....66..405S}, Kepler \citep{2016AJ....151...68K}, and W UMa statistics \citep{2021ApJS..254...10L}, despite their different Galactic coverage and observing strategies. Importantly, the classification uses only light-curve morphology and reproduces these well-known distributions, confirming that it separates physical populations rather than noise-driven classes. Both samples share a lower cutoff at 0.2 days, set by the Gaia DR3 selection \citep{2023A&A...674A..16M}. In EW-type systems, a sharp cutoff at $\sim$0.22 days reproduces the W~UMa period limit, arising from Roche-lobe filling and dynamical/structural stability constraints \citep{10.1111/j.1365-2966.2007.12377.x, 10.1093/mnras/staa2166}, thereby providing further validation of the classification. 

EA/EB-type systems decline toward longer periods due to geometric eclipse probability scaling  $P_{ecl} \propto R/a \propto P^{-2/3}$ and Gaia’s DR3 finite approximately 34 month baseline \citep{2023A&A...674A..16M}. Superimposed aliasing peaks (best visible in Figure~\ref{fig:period_distribution}) at 0.25, 0.5, 1, and 2 days, and broader features near 34 and 57 days, correspond to Gaia’s sampling and scanning-law harmonics  \citep{2023A&A...674A..16M}. These features are present only in the EA/EB-type sample, confirming they are catalogue/observational artefacts rather than effects introduced by the classifier.

\subsection{Ellipsoidal variables and contamination of the EW-type sample}

A small but notable fraction of systems classified as EW-type by \texttt{model\_binary} ($\sim$1.4\%) show periods above the $\sim$1–1.5 day upper limit expected for genuine W UMa-type contact binaries. Such long periods are physically inconsistent with both components filling their Roche lobes on the main sequence, indicating contamination by a morphologically similar population. The most likely contaminants are ellipsoidal variables \citep{1985ApJ...295..143M}, in which tidal distortion produces smooth, sinusoidal variability at half the orbital period, without true eclipses. Their phase-folded light curves can closely resemble low-inclination EW-type binaries in Gaia DR3 data, especially under sparse sampling and limited photometric precision. 

In both cases, the light curves show two similar minima per orbit, with no flat-out-of-eclipse regions, making them effectively indistinguishable in single-band photometry. This limitation is intrinsic and cannot be resolved without additional constraints. Radial velocities or multi-band photometry would provide the most reliable discrimination \citep{1993ApJ...419..344M}. To mitigate this, we apply a conservative period cut, removing EW-type candidates with P > 3 days from the final catalogue. This reduces contamination to a negligible level while removing only a very small number of potential long-period contact systems. The $\sim$1.4\% contamination level is consistent with the expected relative occurrence of ellipsoidal variables in magnitude-limited surveys and is smaller than the $\sim$3.2\% misclassification rate found in external catalogue comparisons (Section~\ref{sec:validation}), indicating that most classification errors arise from genuine morphological ambiguity near the EA/EB and EW-type boundary rather than from ellipsoidal variable contamination.

\begin{figure}
    \centering
    \includegraphics[width=1\linewidth]{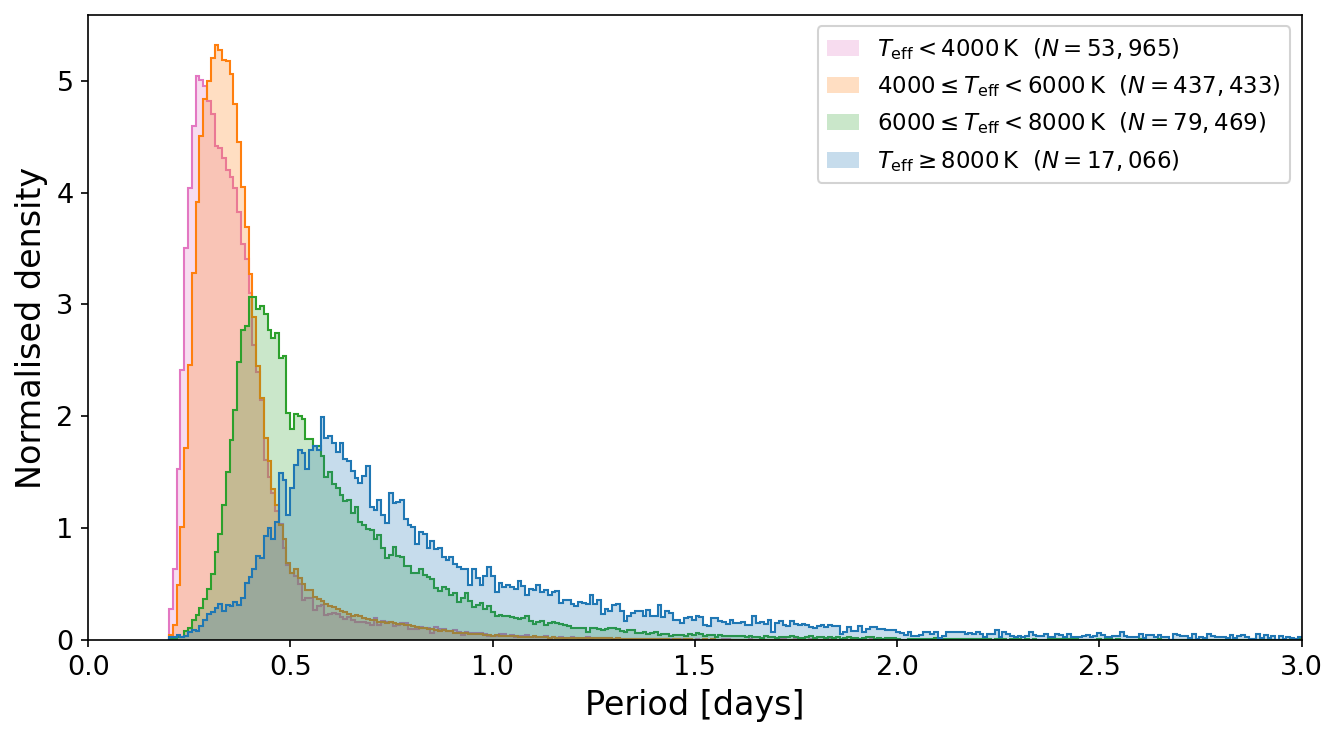}\\[10pt]
    \includegraphics[width=1\linewidth]{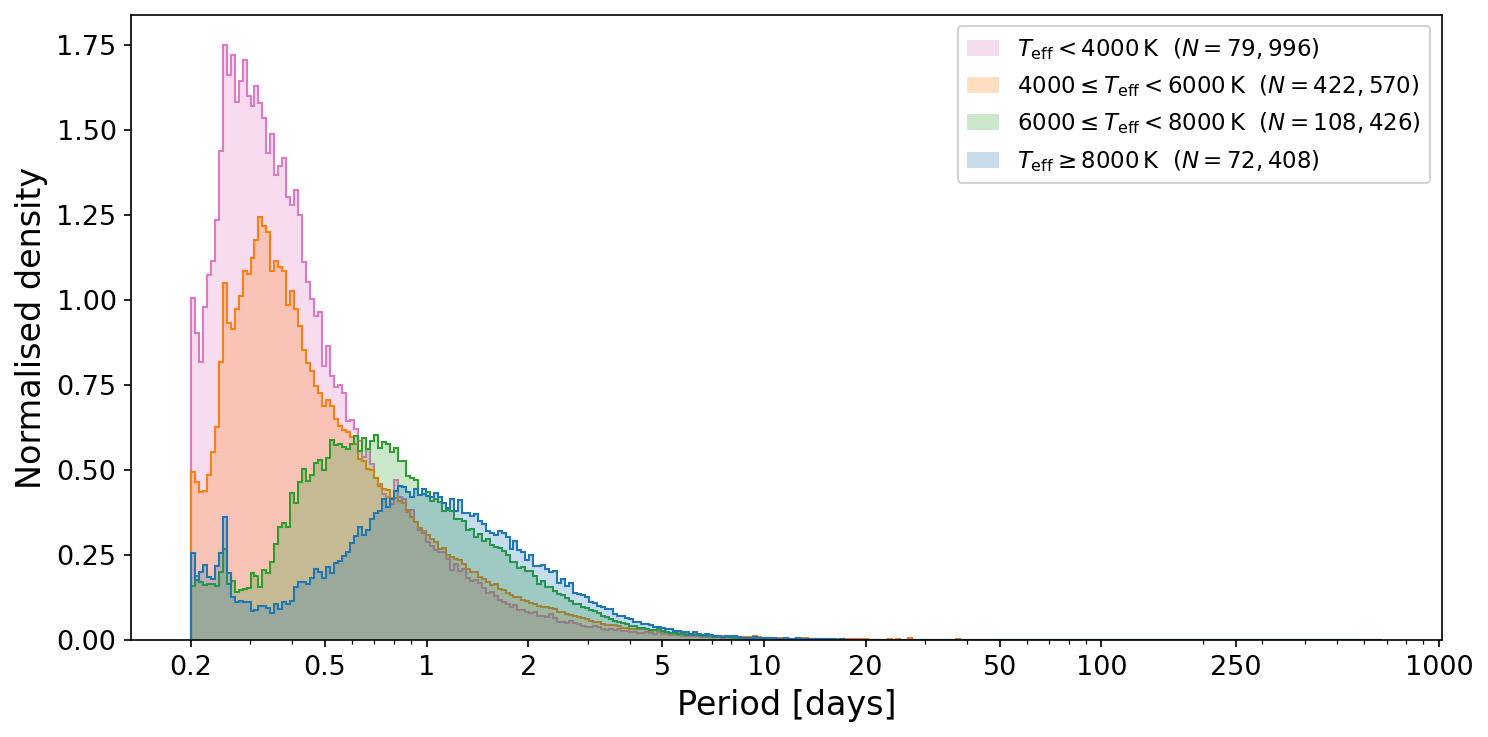}
    \caption{Period distribution of normalised density for EW-type (top panel) and EA/EB-type (bottom panel) Gaia EBs in different temperature ranges.}
    \label{fig:period_over_temp_distribution}
\end{figure}

\subsection{Period distributions as a function of effective temperature}

The dependence of period distributions on effective temperature provides insight into the physical and evolutionary properties of EBs. We divided EA/EB-type and EW-type systems into four temperature bins using GSP-Phot effective temperatures from Gaia DR3. These temperatures are derived by fitting single-star SED models to BP/RP spectra \citep{2023A&A...674A..27A}, which introduces systematic biases in binaries. In EW-type systems, the temperature approximates a luminosity-weighted mean, while in EA/EB-type systems, it may not correspond to either component. Additional biases arise from extinction modelling \citep{2023A&A...674A..28F}. Thus, interpret bin boundaries as approximate population separators. We verified robustness by shifting the bins by $\pm$500 K and found no qualitative changes. 

The EA/EB-type sample (Figure~\ref{fig:period_over_temp_distribution}, bottom) shows a clear temperature-dependent evolution. The density of the coolest bin (<4000 K) peaks at 0.3–0.4 days, consistent with tidally locked M-dwarf binaries \citep{2010ApJ...710..924R}. The 4000–6000 K bin peaks at about 0.4 days with a long tail up to 10 days. The density of the 6000–8000 K bin shifts up to 1 day due to larger stellar radii, while the >8000 K bin peaks at 1–2 days, likely including evolved systems. The monotonic shift in period with temperature reflects the stellar radius–temperature relation \citep{1983ApJ...268..368E} and confirms the consistency of the classification. 

EW-type systems (Figure~\ref{fig:period_over_temp_distribution}, top) show narrow distributions below $\sim$1–2 days in all bins, confirming physical separation from EA/EB-type binaries. The universal cutoff at ~0.22 days is independent of temperature and reflects the W UMa stability limit. The coolest bin (<4000 K) is sparsely populated due to selection effects. The 4000–6000 K bin contains the classical W UMa population peaking at 0.35–0.4 days. The 6000–8000 K bin shows a slight shift toward longer periods (0.4–0.6 days) and a broader distribution, consistent with the transition near about 6500 K from a convective to a radiative envelope, which reduces thermal contact efficiency \citep{2008MNRAS.390.1577G}. The >8000 K bin is the most heterogeneous and includes early-type contact binaries (ECBs) \citep{1981ApJ...245..650M, 2019AJ....157..111Y, 2023PASP..135i4202C}. Larger stellar radii allow contact at longer periods $\sim$1.5–2 days \citep{1983ApJ...268..368E}, explaining the extended tail. Radiative envelopes also permit stronger temperature differences between components, making this regime less consistent with the training assumptions (Table~\ref{tab:parameters}) and more prone to confusion with ellipsoidal variables and $\beta$~Lyrae-type systems. Follow-up spectroscopy or multi-band photometry is recommended for these systems. The consistency of narrow EW-type distributions across all temperature bins validates that \texttt{model\_binary} contamination would broaden distributions or fill the long-period tail, which is not observed. Likewise, the absence of EW-type systems below 0.22 days across all bins confirms that short-period EA/EB-type binaries are not misclassified.

\begin{figure*}
    \centering
    \includegraphics[width=0.45\linewidth]{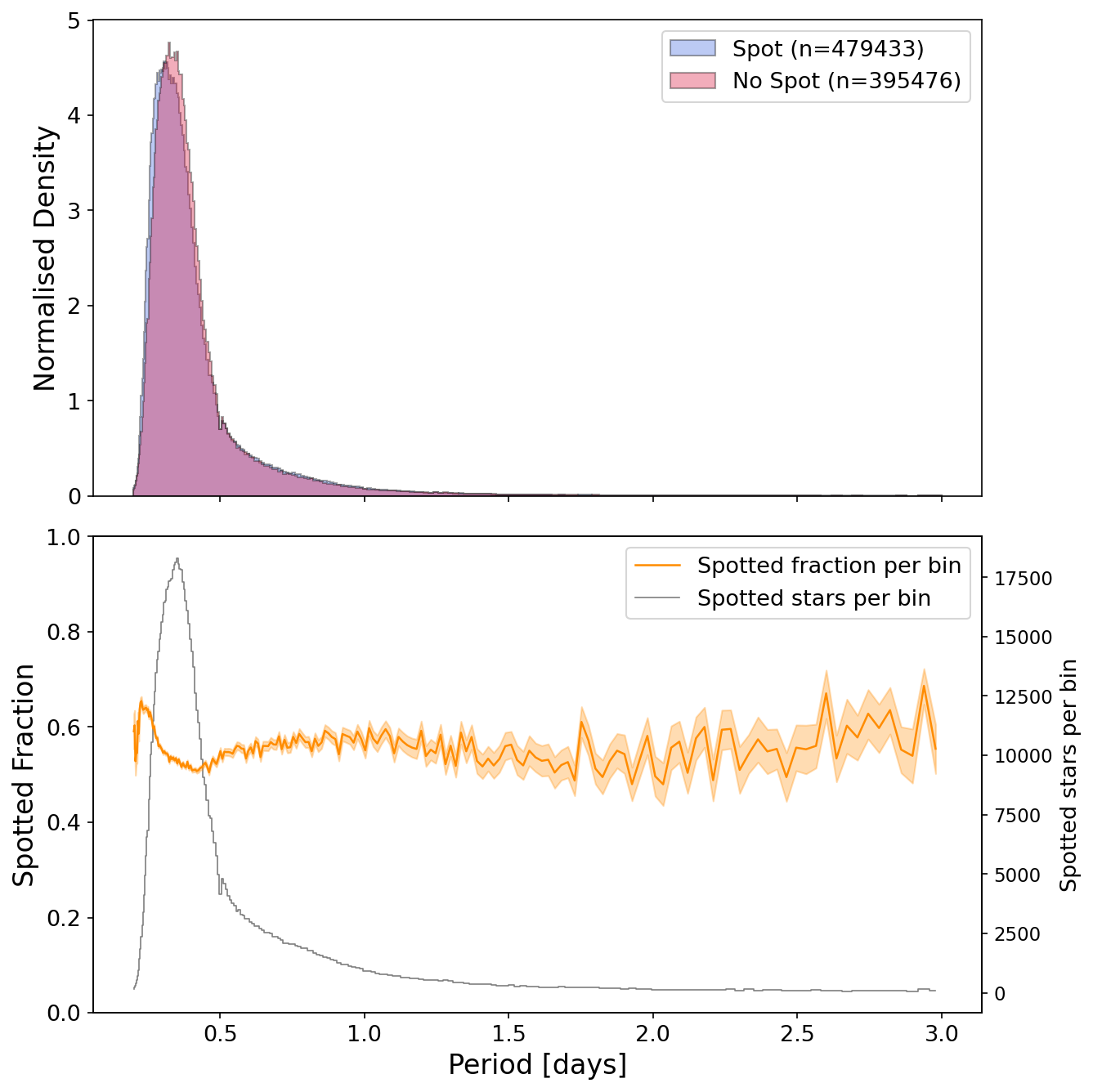}
   \includegraphics[width=0.45\linewidth]{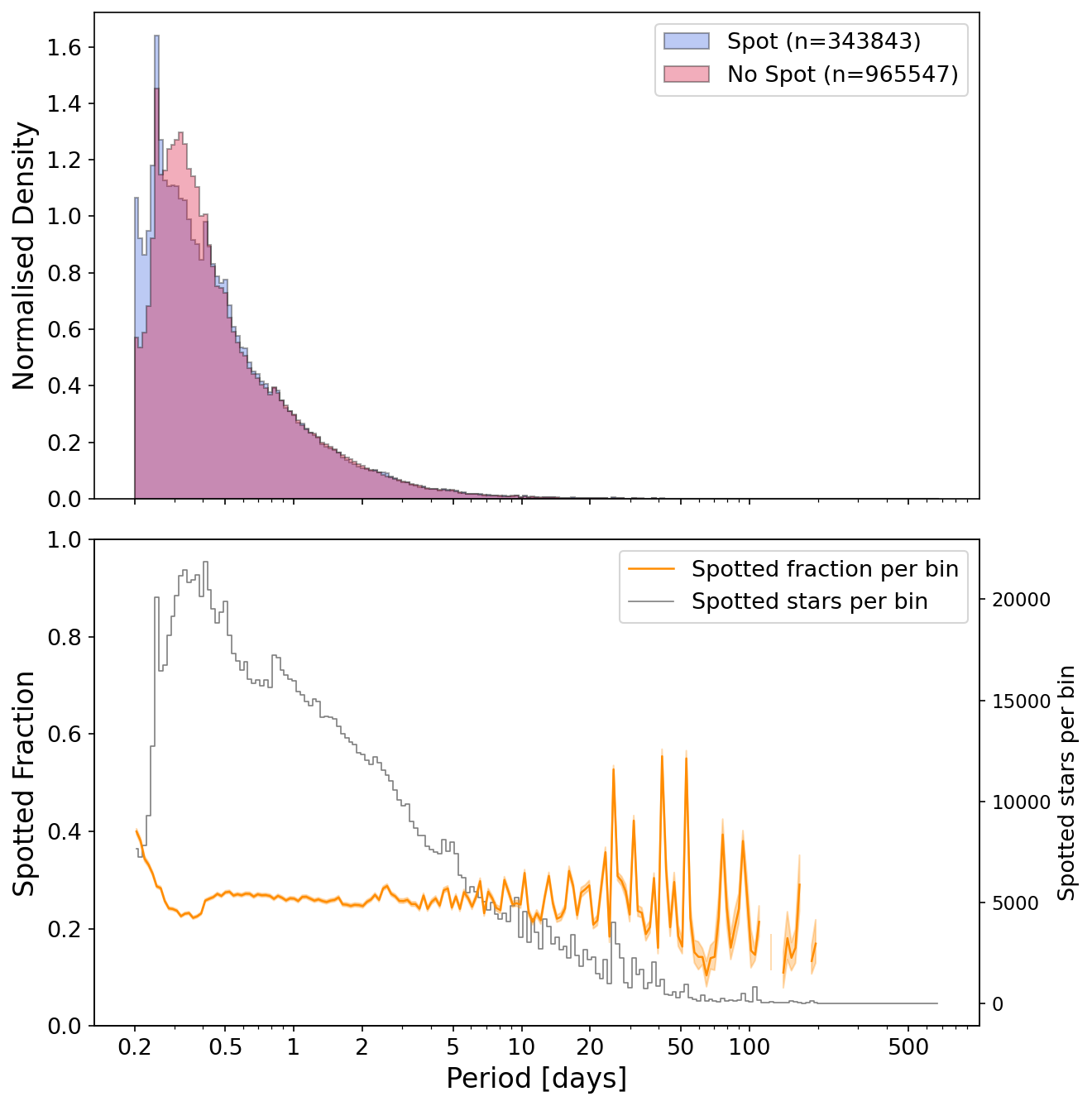}
   \caption{Period distribution of normalised density for systems with and without spots and fraction of spotted systems as a function of period. EW-type systems (left) and EA/EB-type systems (right).}
    \label{fig:period_spot_distribution}
\end{figure*}

\subsection{Spotted versus non-spotted period distributions}

The period distributions of normalised density for spotted and non-spotted systems within each morphological class and fraction of spotted systems as a function of period (Figure~\ref{fig:period_spot_distribution}) provide an additional consistency check for \texttt{model\_spot}. 

EW-type systems show similar overall shapes for spotted and non-spotted populations, both confined to P < $\sim$1 day and peaking at 0.3–0.4 days. However, non-spotted systems exhibit a relative excess at 0.3–0.5 days, while spotted systems dominate slightly below $\sim$0.3 days. This is also visible in the fraction of spotted systems. At the shortest orbital periods ($P \approx 0.22 - 0.30$ days), the spotted fraction reaches an initial local peak around $65\%$, and between $0.3$ and $0.5$ days, where the total number of spotted stars per bin hits its absolute peak, the spotted fraction experiences a slight drop to a local minimum around 50\%. As the period increases beyond $0.5$ days, the spotted fraction remains roughly constant, around 55\%-60\%. This is consistent with rotation-driven magnetic activity: intermediate periods favour strong convection and differential rotation in W UMa systems \citep{2008MNRAS.390.1577G}, while at the shortest periods magnetic activity may be saturated, reducing the detectability of coherent spot signatures. The overall spotted fraction in EW-type systems is 54.8\%, reflecting their higher magnetic activity due to rapid tidal synchronisation. 

For EA/EB-type binaries, spotted systems are also concentrated at short periods, peaking at about 0.3–0.4 days vs 0.4- 0.5 days for non-spotted ones in the density diagram. This is also shown in the spotted-fraction diagram, where, at the shortest periods, the spotted fraction reaches its maximum, peaking around 35\%-40\%. As the period increases, the fraction reaches a minimum of around 25\%. For $P>n 0.5$ days, the fraction of spotted systems remains nearly flat.  Such a behaviour is consistent with tidal locking and enhanced magnetic activity in rapidly rotating stars \citep{2010ApJ...710..924R}. It reflects the activity–rotation relation: long-period EA/EB-type binaries rotate slowly and are weakly active, making detectable spots unlikely. The result confirms that \texttt{model\_spot} captures a genuine astrophysical signal rather than producing spurious detections. It also implies that the global 26.6\% spotted fraction in EA/EB-type systems is dominated by short-period binaries, and that the true spot incidence at P < 2 days is significantly higher. 

A key caveat is completeness. As shown in Section~\ref{sec:performance}, texttt{model\_spot-det} has a recall of 70.1\%, so it misses many spotted EA/EB-type systems. Thus, all reported spotted fractions and distributions are lower bounds, biased toward large or high-contrast spots. In contrast, texttt{model\_spot-over} is more complete (recall 95.4\%), making the EW-type results more representative of the true population.

\section{Conclusion}

We presented a hierarchical computer vision pipeline for morphological classification of EBs in the Gaia DR3 EB catalogue, applied to 2,184,299 light curves. The pipeline combines two fine-tuned ResNet-18 models: \texttt{model\_binary}, which separates EA/EB-type and EW-type systems, and \texttt{model\_spot}, which identifies spot signatures within each class. We specifically addressed the synthetic-to-real domain gap identified by \citet{2025A&C....5300998P}, showing that previous poor generalisation resulted from hexagonal binning and unrealistic cadence augmentation. Our models instead use multi-channel image representations that preserve the sparse structure of the Gaia light curve and employ a four-step augmentation pipeline calibrated to the actual Gaia cadence distribution. 

\texttt{model\_binary} achieves 95.6\% accuracy, 95.4\% recall, and 95.7\% F1-score on synthetic data. The EW-type spot classifier achieves 97.4\% accuracy and 95.4\% recall, whereas the EA/EB-type spot classifier achieves 84.5\% accuracy and 70.1\% recall, limited primarily by Gaia sampling and photometric noise. Validation against external catalogues confirms reliable transfer to real data. Agreement reaches 96.0\% for WUMaCat \citep{2021ApJS..254...10L}, 100\% for DEBCat \citep{2015ASPC..496..164S}, and 96.8\% for the ASAS-SN detached EB catalogue \citep{2022MNRAS.517.2190R}. We interpret the lower agreement with the OGLE EB catalogue as a limitation of phenomenological, template-based classification rather than our physically motivated scheme. Spot validation against WUMaCat yields 55.9\% agreement, which is reasonable given the heterogeneous literature sources and the transient nature of stellar spots. 

When applied to the full Gaia sample, the pipeline identifies 874,909 EW-type systems (40.1\%) and 1,309,390 EA/EB-type systems (59.9\%). Of these, 479,433 EW-type systems (54.8\%) and 343,843 EA/EB-type systems (26.6\%) are classified as spotted. The resulting statistical properties are fully consistent with known EB physics. The period distributions recover the classical morphologies found in ASAS, OGLE, and Kepler surveys, including the W UMa cutoff near 0.22 days. Temperature-dependent distributions reproduce the expected stellar radius–temperature relation \citep{1983ApJ...268..368E}, while the hottest EW-type bin (>8000 K) reveals a heterogeneous population including early-type contact binaries \citep{1981ApJ...245..650M} and ellipsoidal variables. Spot distributions follow the expected activity–rotation relation in both morphological classes \citep{2008MNRAS.390.1577G,2010ApJ...710..924R}. 

The main limitations of our models are the use of single-band Gaia $G$ band photometry and incomplete spot-detection efficiency for EA/EB-type systems. Multi-band photometry, radial velocities, and improved residual-based spot training should further improve classification performance. The resulting catalogue provides the morphological basis for future large-scale physical LC modelling with codes such as PHOEBE and ELISa. 

The full catalogue is available through the Table Access Protocol (TAP) service of the  Slovak Virtual Observatory (SkVO) at \url{https://skvo.science.upjs.sk/tap} under the 
table identifier \texttt{upjs\_gaia\_eb.classification}.
Trained model weights and training and classification scripts are publicly available in our GitHub repository \texttt{https://github.com/astroupjs/GaiaEB}

\begin{acknowledgements}
    This research was supported by the Slovak Research and Development Agency under Contract No. APVV-24-0160. M.G was supported by EU NextGenerationEU through the Recovery and Resilience Plan for Slovakia under project No. 09I03-03-V04-00262. Y.M. was funded by the EU NextGenerationEU through the Recovery and Resilience Plan for Slovakia under project No. 09I03-03-V01-00011. M.V. was supported by the VEGA grant of the Slovak Academy of Sciences (No. 2/0033/26).
\end{acknowledgements}

%
%
\bibliographystyle{aa} 
\bibliography{references} 

\clearpage
\appendix
\counterwithin{figure}{section}
\onecolumn
\section{Additional figures} 


\begin{figure}[H]
    \begin{minipage}[t]{0.45\textwidth}
        \centering
        \includegraphics[width=\textwidth]{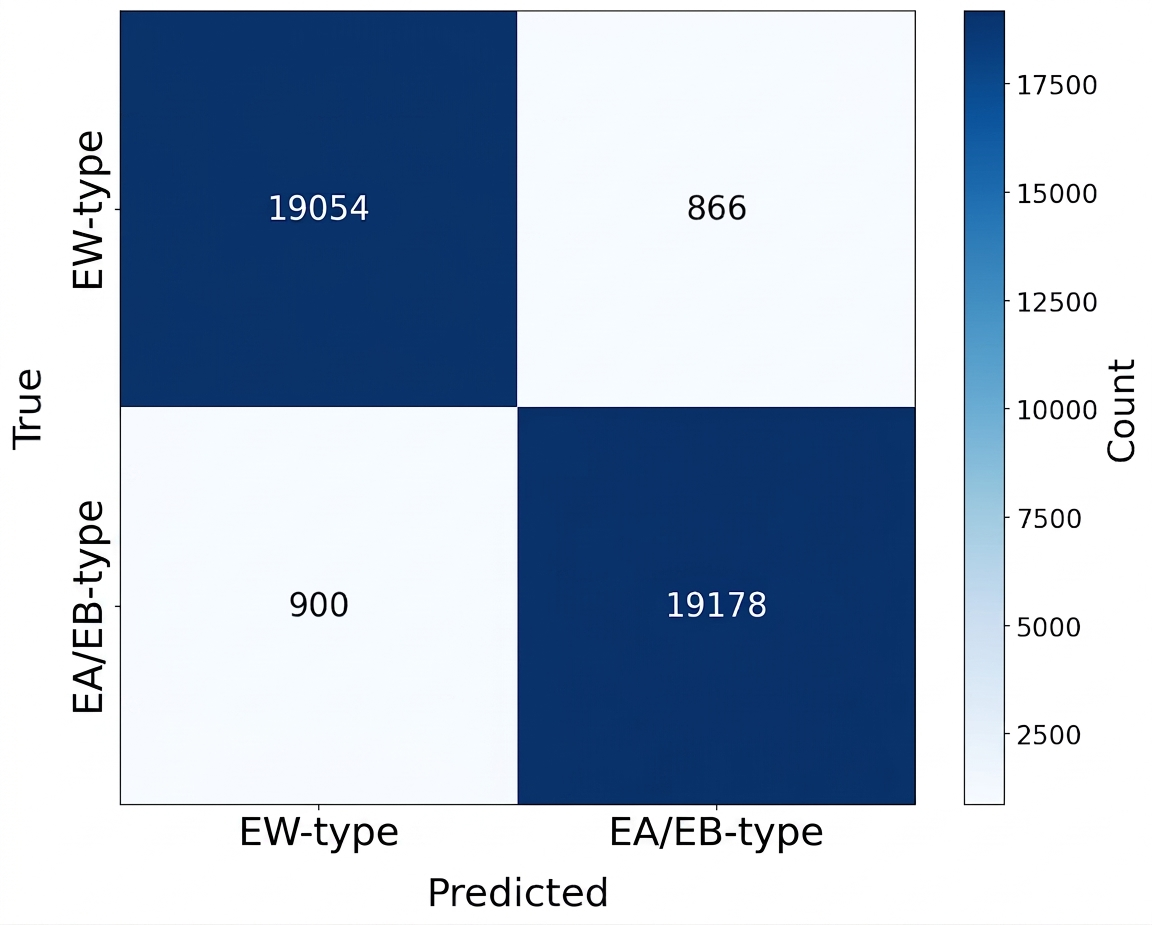}\\[2pt]
        \includegraphics[width=\textwidth]{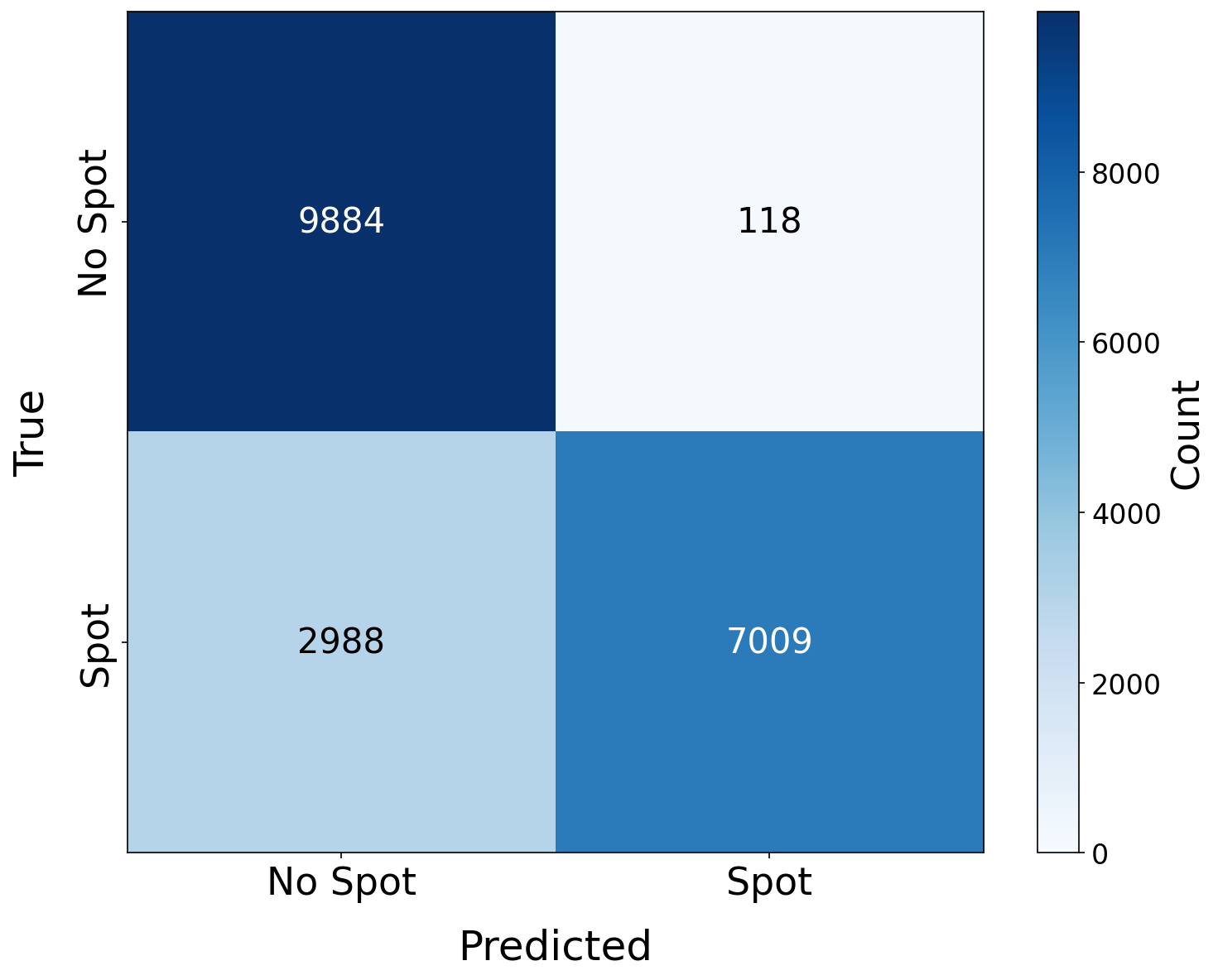}\\[2pt]
        \includegraphics[width=\textwidth]{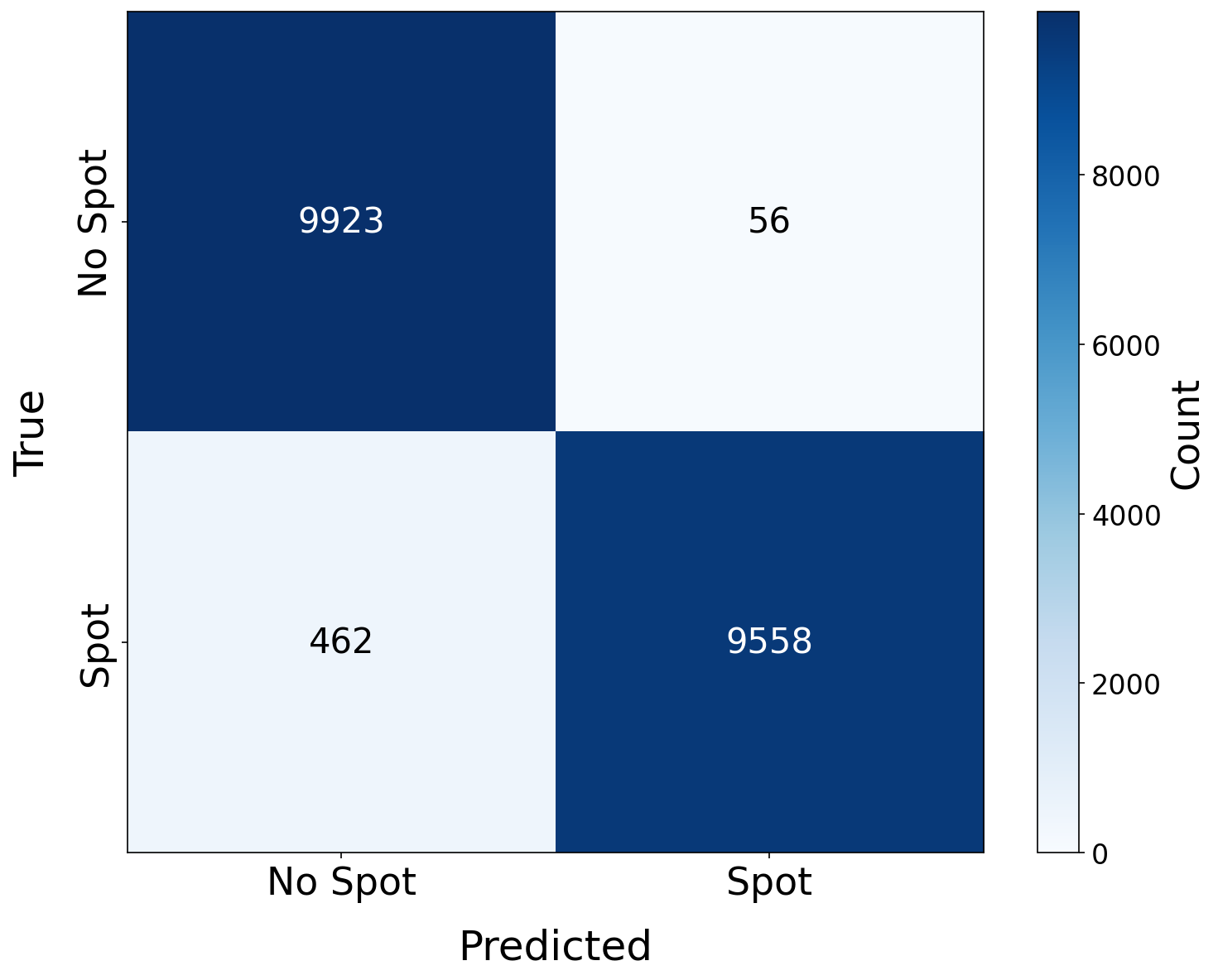}
        \captionof{figure}{Confusion matrices (from top) for \texttt{model\_binary} and
    \texttt{model\_spot} trained for EA/EB-type and EW-type systems.}
    \label{fig:confusion}
    \end{minipage}
    \hfill
    \begin{minipage}[t]{0.52\textwidth}
    \vspace{-6.65cm}
        \centering
        \includegraphics[width=\textwidth]{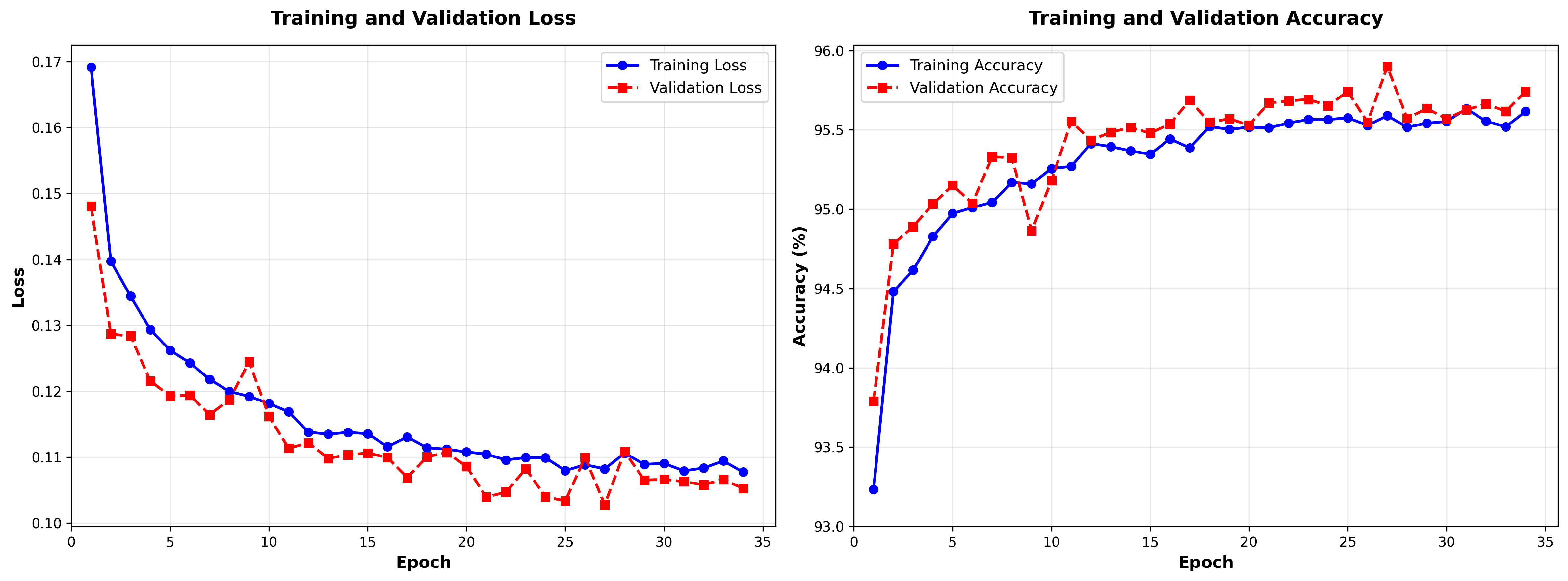}\\[2pt]
        \includegraphics[width=\textwidth]{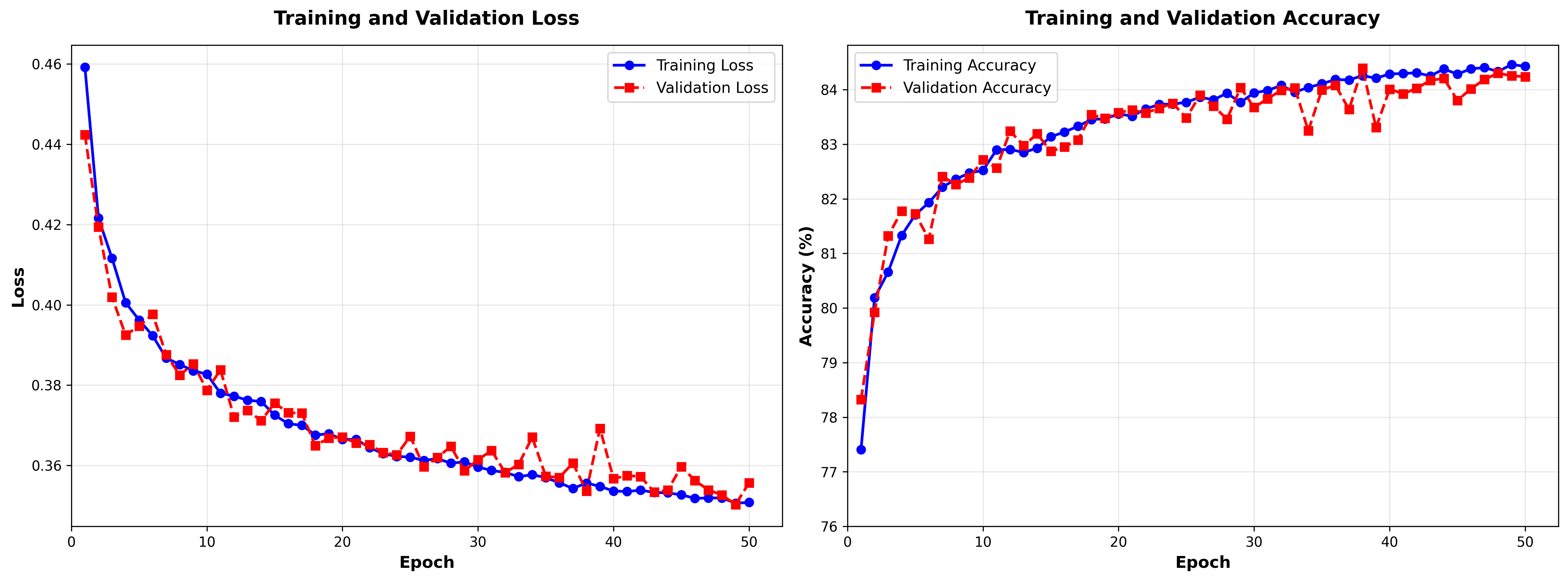}\\[2pt]
        \includegraphics[width=\textwidth]{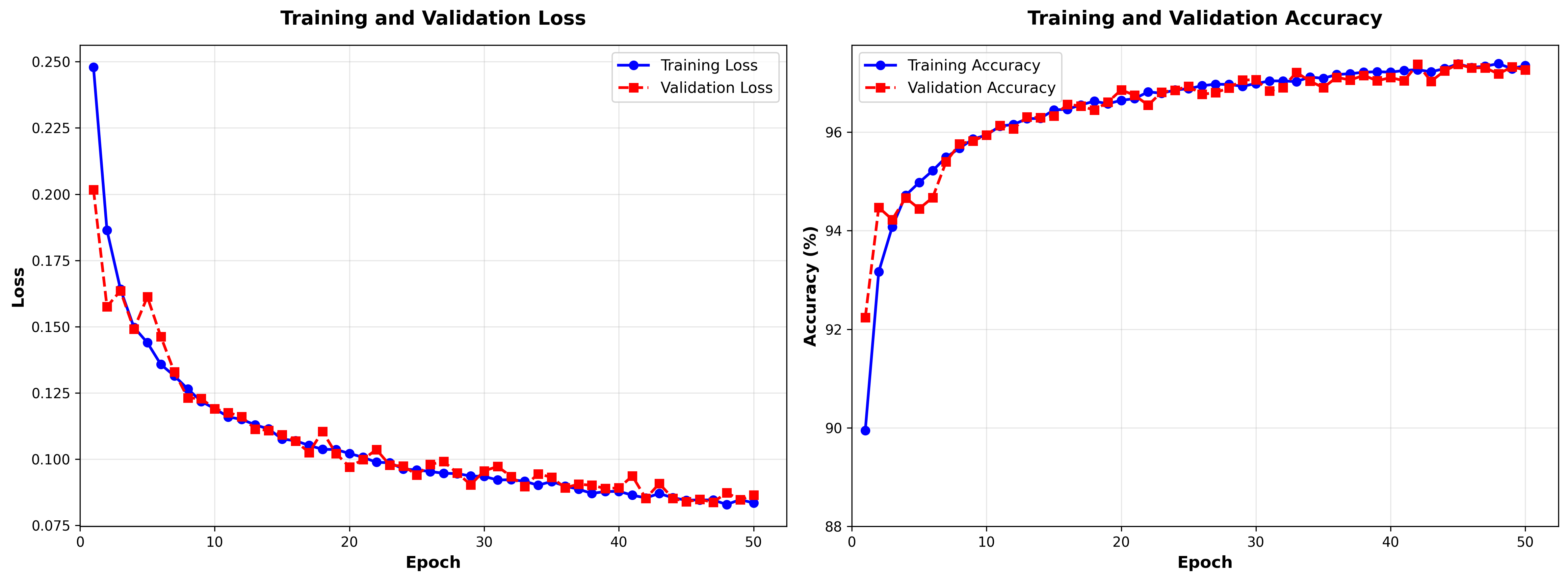}
        \captionof{figure}{Training and validation loss and accuracy curves (from top) for \texttt{model\_binary} and \texttt{model\_spot} trained for EA/EB-type and EW-type systems.}
    \label{fig:curves}
    \end{minipage}
    
\end{figure}

\twocolumn

\begin{figure*}[h]
   \centering
 \includegraphics[width=0.8\linewidth]{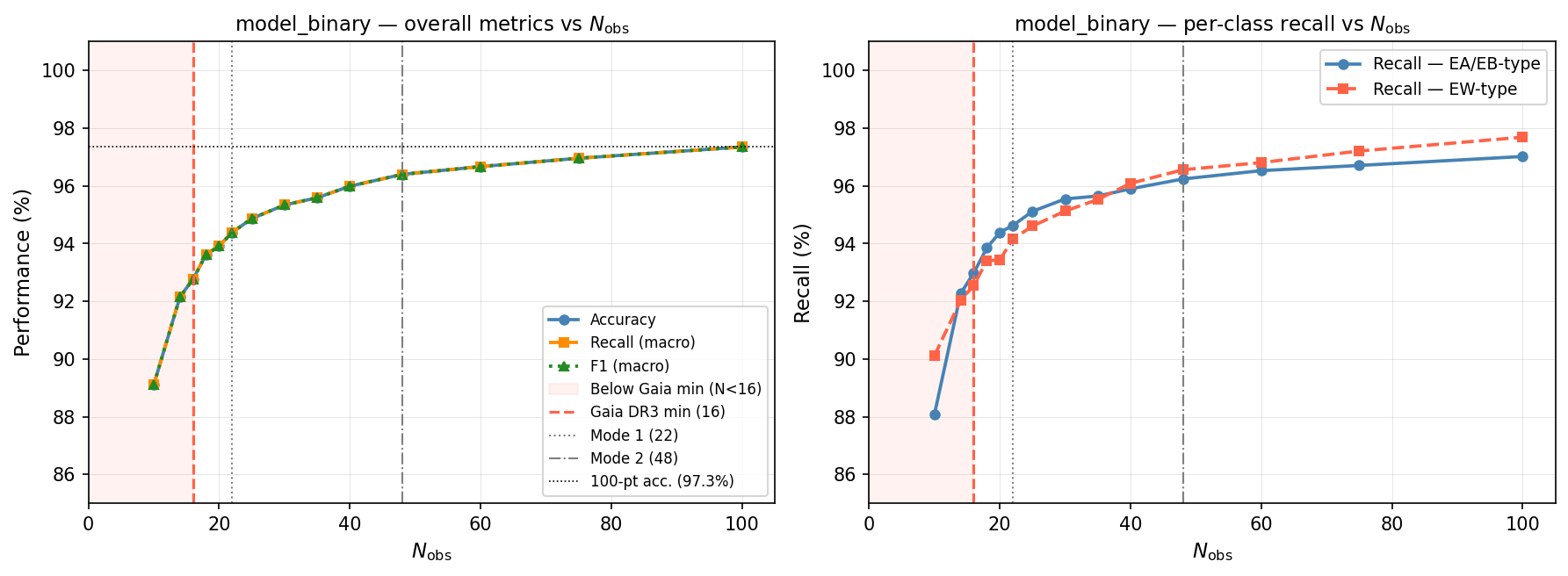}
    
  \caption{Performance of \texttt{model\_binary} versus the number of observations per light curve, $N_\mathrm{obs}$}
    \label{fig:performance}
\end{figure*}

\begin{figure*}[h]
   \centering
 \includegraphics[width=0.75\linewidth]{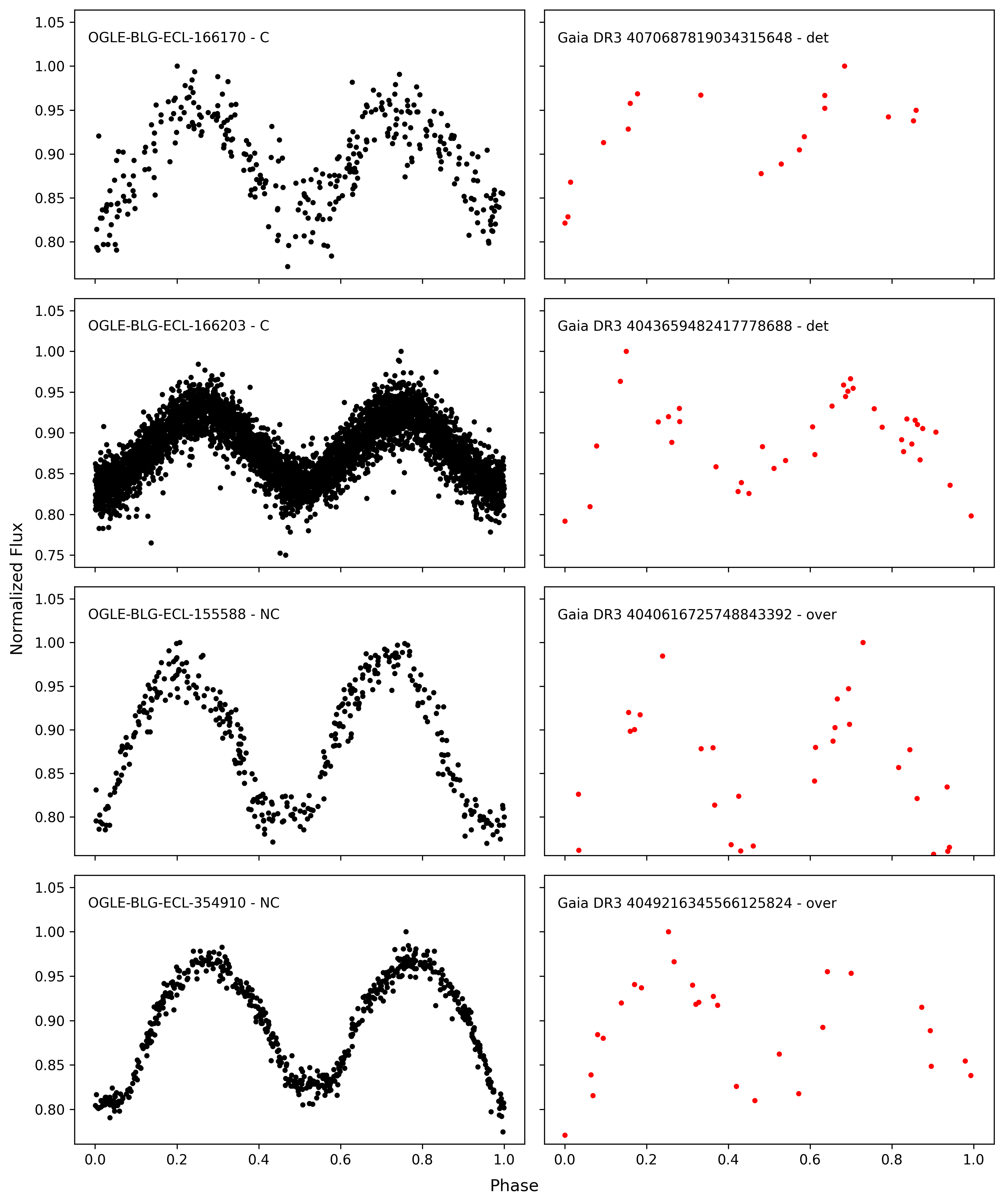}
    
  \caption{Examples of misclassified light curves.}
    \label{fig:missclas}
\end{figure*}

\begin{figure}[t]
    \centering
   \includegraphics[width=1\linewidth]{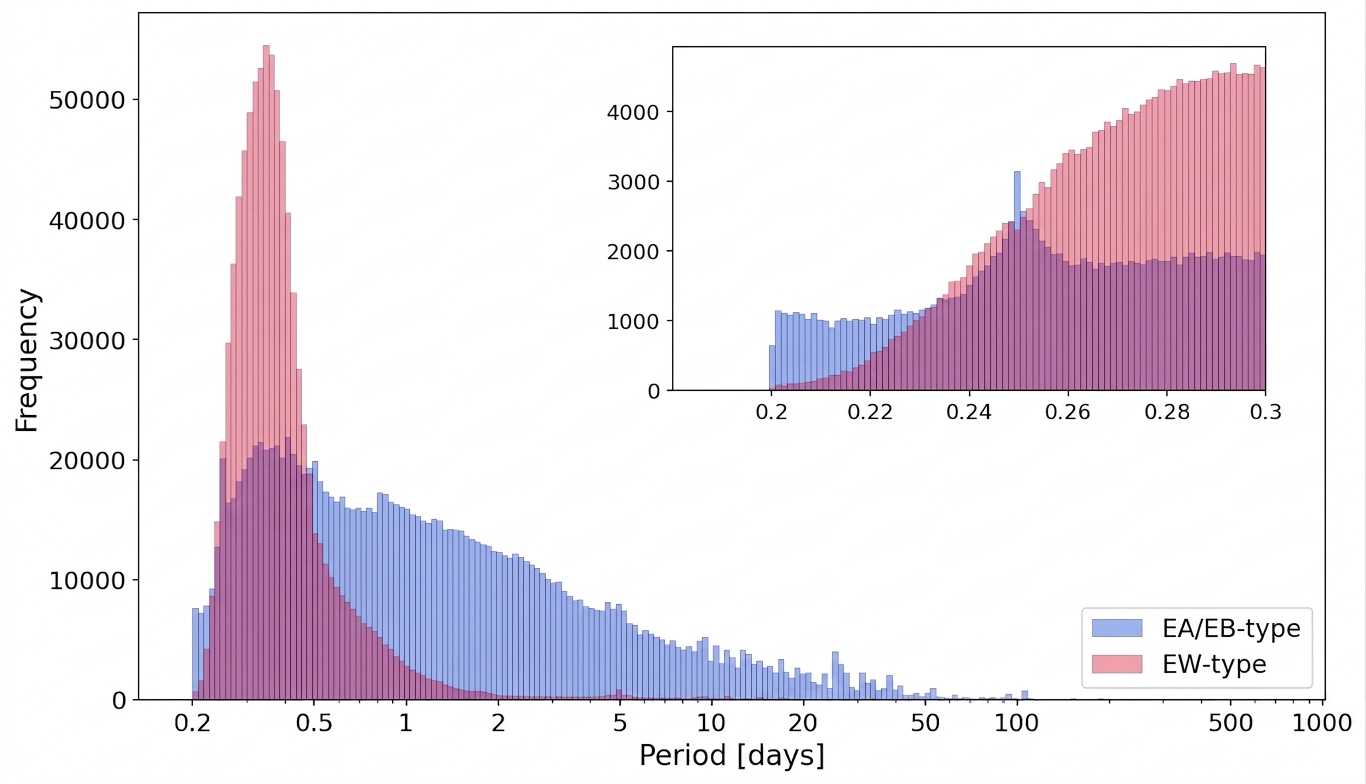}
    \caption{ Period distribution (in logarithmic scale) of EA/EB-type and
EW-type Gaia EBs and a detailed view of the short-period range
< 0.3 days.}
    \label{fig:period_distribution}
\end{figure}
\end{document}